\documentclass[reprint,aip,cha,twocolumn]{revtex4-2}
\usepackage{graphicx}
\usepackage{booktabs}

\draft %

\begin{document}

\title{Ensemble Mean vs. Multiple Climates in Earth System Models: A Proof of Concept Based on the El Ni\~no--Southern Oscillation} %

\author{Dmitry Mukhin}
\email[Dmitry Mukhin: ]{mukhin@ipfran.ru}
\affiliation{A.V. Gaponov-Grekhov Institute of Applied Physics of the Russian Academy of Sciences, Nizhny Novgorod, Russia}

\author{Semyon Safonov}
\email[Semyon Safonov: ]{s.safonov@ipfran.ru}
\affiliation{A.V. Gaponov-Grekhov Institute of Applied Physics of the Russian Academy of Sciences, Nizhny Novgorod, Russia}

\date{\today}

\begin{abstract}
Traditional analysis of Earth System Model (ESM) ensembles relies on a linear decomposition of dynamics into forced and internal components, often using the multi-model mean to project future climate changes. However, this approach overlooks the fundamentally nonlinear nature of the climate system and the hypothesis that models can generate heterogeneous metastable regimes (``multiple climates''). Focusing solely on the ensemble mean obscures the underlying physics and underestimates the amplitude of observed climate changes.

In this paper, we propose a nonlinear paradigm for ESM ensemble analysis. We introduce a variance-weighted geometric similarity measure between individual climate realizations, based on intersecting phase subspaces of dominant dynamical modes. Using this metric alongside Newman's spectral modularity maximization, we represent the multi-model ensemble as a network graph and partition it into clusters corresponding to distinct climates. 

As a proof of concept, we apply this method to the El Ni\~no--Southern Oscillation (ENSO) using MMLEA2 experiments. We demonstrate that the identified clusters transcend individual model boundaries and exhibit unique dynamical properties, revealing significant differences in power spectra (e.g., shifts in dominant periodicities from $\sim$3.5 to 5 years) and statistical skewness. Classifying historical reanalysis observations by evaluating their specific contribution to network modularity allows us to match the real world with a specific generated climate without disrupting the network topology. This approach avoids the physical distortions inherent to linear averaging and may significantly reduce the uncertainty of future ENSO projections.
\end{abstract}


\maketitle %
\begin{quotation}
Predicting future climate changes relies on large ensembles of Earth System Models. Traditionally, scientists average the outputs of all these different models to estimate future trends. However, because the Earth's climate is a complex, highly nonlinear system, different model -- or even the same model starting from different initial conditions -- can generate fundamentally distinct, parallel climate regimes. Averaging these fundamentally different regimes together blurs the underlying physics, effectively creating a non-physical "average" climate that artificially dampens predicted extremes.

In this study, we propose a new nonlinear approach to analyze multi-model ensembles using complex network theory. Rather than averaging outputs, we calculate the geometric similarity of the dominant spatial patterns in each model run and represent the entire ensemble as a network graph. Applying this to El Ni\~no--Southern Oscillation, we found that the model runs naturally cluster into four distinct "climates," each possessing unique physical and dynamical properties, such as different cycle frequencies and warm-cold asymmetries. Crucially, when we introduced real-world historical observations into this network, we could quantify their topological compatibility with each regime. This network-based classification allowed us to reject simulated climates that are structurally incompatible with the real world, while identifying the specific regime that provides the strongest match. By filtering out incompatible future trajectories, this method avoids the physical distortions caused by traditional averaging and offers a pathway to reduce the uncertainty of climate forecasts.
\end{quotation}
 
\section{Introduction and conceptualization}\label{sec:intro}

Currently, significant efforts are being made to study the climate system in order to predict climate change in response to anthropogenic forcings. The state-of-the-art Earth System Models (ESMs) included in the Climate Model Intercomparison Project (CMIP) \cite{Eyring2016} are continually being improved to provide increasingly realistic, high-resolution climate variability across all system components, such as the atmosphere, ocean, ice, soil, etc. ESMs, as highly complex coupled dynamical models of massive dimensionality, inherit many properties of the real climate system, e.g., responses to external factors such as CO$_2$ or aerosol emissions, as well as rich internal variability over a wide range of spatiotemporal scales. What is impossible with the real climate can be done with a model climate in a fairly simple way: repeatedly restarting the system from different initial conditions under the same external forcings to collect a test ensemble of climate realizations. The ensembles of samples so obtained potentially provide an opportunity to investigate both linear and nonlinear responses of the system to forcings, to predict climate evolution, and to uncover internal behavior modes. Differences between ESMs---including subgrid-scale parameterizations, atmosphere-ocean interactions, convection, and cloud formation---lead to systematic errors and uncertainties in global and regional climate reproduction that are specific and may vary in their extent between different models and even different experiments. Ensemble experiments allow ESMs to be assessed for their ability to simulate real climate dynamics and to compare their properties across different aspects.

In investigating climate properties from a model ensemble, the conventional approach is based on decomposing the dynamics into ``forced'' and ``internal'' components \cite{Deser2020,Wills2020}. The former is defined as a component that remains the same and is synchronized with the forcing across all experiments; it is treated as a response of the ESM to the forcing. In particular, such an interpretation of the model response to forcing underlies the CMIP future projections of climate change obtained from multi-model ensembles \cite{Lee2021,Tebaldi2021}. The internal component, being a residual after removing the forced component, is dependent on the initial conditions and is hence not coherent across the realizations. It is usually associated with the intrinsic dynamical properties of the system. There is a set of effective methods for statistically distinguishing these components optimally from a given (often not very large) number of realizations. For example, the forced component can be calculated using the signal-to-noise pattern maximization method (S/NP filtering \cite{Wills2018}), and the residuals can be studied using spatio-temporal decomposition methods such as average predictability time analysis (APT \cite{DelSole2009,Mukhin2023}) or linear dynamical mode decomposition (LDM \cite{Gavrilov2020}). The recently developed ensemble LDM method \cite{Gavrilov2024} allows for the joint identification and analysis of both the forced signal and modes of internal variability, as well as their spatial patterns.

Although the modes so obtained can be useful for ESM inter-comparison \cite{Gavrilov2024,Buyanova2025}, attempts at their physical interpretation raise the question of how adequately this linear representation captures the climate system's response to forcing. In general, the solution of a nonlinear dynamical system cannot be simply decomposed into a sum of forced and intrinsic components. Instead, forcing can affect the entire variability, including the distribution of system states and spectral properties, not just the ensemble mean. Although the evolution of the ensemble mean is induced by forcing and is indeed a part of the forced response of the system, the extent to which this linear component characterizes the full forcing impact remains unknown. An unjustified focus on the ensemble mean in studying climate responses may be one reason---in addition to systematic errors in the ESMs themselves---why ESM-based ensembles underestimate \cite{Wills2026,Scaife2018} observed climate changes.

Keeping in mind that at a fundamental level climate dynamics are governed by essentially nonlinear laws, we cannot a priori reject manifestations of nonlinearity in both the observed data and ESM behavior. More specifically, before interpreting the ensemble mean as valuable information for assessing climate change, the hypothesis of heterogeneity in the ESM phase space, which can lead to the system getting stuck in long-lived metastable regimes, should be considered and tested. Metastable behavior of the climate on various time scales, from days to hundreds of millions of years, has been studied in many works: for example, supercycle transitions from a snowball to a warm Earth \cite{Hoffman1998}, Pleistocene glacial cycles \cite{Paillard1998,Mukhin2019}, switches between Atlantic Meridional Overturning Circulation (AMOC) states \cite{Rahmstorf2002}, mid-latitude atmospheric circulation regimes \cite{Corti1999,Mukhin2025}, etc. In the hypothesized case of pronounced metastability in ESM dynamics, each metastable regime, depending on the initial conditions, can be treated as a separate ``climate''; it might have its own dynamical properties, including its response to forcing, which differ from the properties of other regimes. Actually, this hypothesis leads to the following assumptions:
\begin{enumerate}
\item Each ESM can generate multiple climates, and climate changes given a known forcing are generally different across different climates. The lifetime of a climate may be longer than the duration of ESM historical realizations.
\item Each ESM may have climates that are similar to those in other ESMs, as well as its own unique climates.
\item The real climate realization, taken from historical measurements/reanalysis, belongs to a specific climate (regime) of the climate system unknown to us. While this assumption is physically intuitive, it presents a fundamental limit. Since we possess only a single, unrepeatable realization of the real climate system, we lack a definitive ground truth. We simply do not have the information to assess how typical our historical observations are for the true system, meaning that any standard treating the observed realization as an absolute benchmark for models is inherently flawed.
\end{enumerate}

To evaluate the first two assumptions, the analysis of ESM ensembles should focus on the identification of clusters, or communities, of realizations corresponding to different climates. We must allow a cluster to consist of realizations from different ESMs (i.e., to lie at the intersection of ensembles from different ESMs), because we cannot reject the possibility that different models generate the same climate. Given the fundamental limit introduced by the third assumption, the best we can do is to match the historical realization to one of the identified climates from a multi-model ESM ensemble, operating under the premise that the climates generated by ESMs and the real system intersect. Thus, if we have a large ensemble of historical experiments from a set of ESMs, such that each model contributes a large number of its own realizations, we can add the observed realizations (e.g., from several reanalyses) to this ensemble and identify the cluster to which the reanalyses belong. Such a cluster is expected to characterize the current real climate better than the entire ensemble does; therefore, further analysis and inferences about climate phenomena, including future projections, should be conducted using this specific subset of the ensemble. We can also expect that assessments of future climate characteristics will be less uncertain with this approach, up to a certain lead time. The reasoning behind this is that if the system was in a certain regime during the observation interval, there is a high probability it remains in this regime for some time after the observations. Then, after a sufficiently long time, an ESM will likely transition to a different climate, and the forecast uncertainty will increase, eventually equaling the uncertainty generated by the entire ensemble.

Clustering a (multi)model ensemble implies using some measure of closeness or similarity between realizations. The most recent and valuable contribution to this task is the work of DelSole and Tippett \cite{DelSole2021Part1,DelSole2021Part2}, which elaborated such a measure based on calculating the distance/similarity of multi-lag auto-regression (AR) models derived from two samples. Here, we suggest another, geometrical approach to construct similarity, shifting the focus from the spectral characteristics of the observed behavior to the phase subspaces of the ESMs that capture a substantial amount of the observed variability in each sample. Within this approach, we analyze low-dimensional bases capturing large-scale spatial-temporal structures in each process and measure the fraction of the sample's variance that is shared by both bases. Assuming the ``full'' spaces that each realization spans are the same (e.g., temperatures at the nodes of the same grid), this quantity shows how different the embedding spaces of dominant structures are for the two tested experiments, regardless of the spectral and statistical properties of the samples. If, for example, such subspaces are orthogonal, then our two realizations likely originated in completely different parts of the ESM's phase spaces and therefore belong to different climates; in this case, we will have zero similarity.

The article is organized as follows. In the Methods section, we introduce the similarity measure, explain the procedure for constructing and partitioning the graph of the multi-ESM ensemble, and evaluate the belonging of reanalysis samples to the obtained clusters (climates). In the Results section, we analyze large ensembles of experiments with a set of ESMs from the MMLEA2 project\cite{MMLEA2}, with a focus on the El Ni\~no--Southern Oscillation (ENSO) phenomenon. We outline a set of climates in that region that the ESMs can generate and demonstrate the specific properties of each climate as well as its projections into the future. In the Discussion, we summarize the advances and pitfalls of the approach and discuss prospects for further developments and applications.   

\section{Methods}
\label{sec:methods}

\subsection{Similarity measure}
\label{subsec:similarity}

Suppose we have two climate realizations, $\mathbf{R}_x$ and $\mathbf{R}_y$, which are spatially distributed time series of some climatic variable covering the same area of the Globe. These samples can be the outputs of either two runs of the same ESM or two different ESMs. For simplicity, we assume the time series are of the same length and defined on the same geographical grid with $D$ nodes, meaning both are embedded in a common $D$-dimensional state space.

Suppose we are interested in the behavior of the $d$ components of each sample that capture the maximal variance. These are the time series $\mathbf{X}$ and $\mathbf{Y}$ representing the projections of the $D$-dimensional states onto orthogonal bases $\mathbf{V}_x$ and $\mathbf{V}_y$. These bases are defined by the first $d$ empirical orthogonal functions (EOFs) of $\mathbf{R}_x$ and $\mathbf{R}_y$, such that $\mathbf{X} = \mathbf{V}_x \mathbf{V}_x^T \mathbf{R}_x$ and $\mathbf{Y} = \mathbf{V}_y \mathbf{V}_y^T \mathbf{R}_y$.

In general, the bases $\mathbf{V}_x$ and $\mathbf{V}_y$ have different orientations in the full state space but may not be completely orthogonal to one another. If we concatenate $\mathbf{X}$ and $\mathbf{Y}$ along the time axis, the resulting joint sample $\mathbf{X} \cup \mathbf{Y}$ will generally span a $2d$-dimensional space. However, if $\mathbf{R}_x$ and $\mathbf{R}_y$ are samples from the same dynamical regime of the model, $\mathbf{V}_x$ and $\mathbf{V}_y$ will be very close and share much of the joint sample variance, causing the combined basis to degenerate toward a $d$-dimensional space. In contrast, when the underlying regimes are different, the bases tend to be nearly orthogonal, capturing independent portions of the variance.

To define a robust measure of similarity between $\mathbf{R}_x$ and $\mathbf{R}_y$ for a given $d$, we calculate the shared variance of the normalized samples. Mathematically, this represents the average fraction of each sample's variance captured by the other's principal subspace, expressed as:
\begin{equation}
S_d = \frac{1}{2} \left( \frac{\mathrm{Tr}[\mathbf{V}_y^T \mathbf{C}_x \mathbf{V}_y]}{\mathrm{Tr}[\mathbf{C}_x]} + \frac{\mathrm{Tr}[\mathbf{V}_x^T \mathbf{C}_y \mathbf{V}_x]}{\mathrm{Tr}[\mathbf{C}_y]} \right),
\end{equation}
where $\mathbf{C}_x$ and $\mathbf{C}_y$ are the sample covariance matrices of $\mathbf{X}$ and $\mathbf{Y}$, respectively. Both matrices are of size $D \times D$ and have rank $d$. It is easy to see that this quantity ranges from 0, when $\mathbf{V}_x \perp \mathbf{V}_y$, to 1, when all vectors of the basis $\mathbf{V}_y$ are linearly dependent on the vectors from $\mathbf{V}_x$.

\subsection{Significance testing}
To assess the statistical significance of the obtained similarity $S_d$ and to rule out spurious phase space intersections caused by high spatial and temporal autocorrelation, we employ a non-parametric approach based on spectral surrogates. Specifically, we construct an empirical null-hypothesis distribution for $S_d$ by randomizing the phases of the space-time fields in the Fourier domain. 

Since our current analysis focuses on the El Ni\~no--Southern Oscillation (ENSO) phenomenon within a localized domain, a rectangular approximation of the spatial grid is sufficient. The surrogate generation procedure is as follows: for the truncated (reconstructed) space-time sample $\mathbf{X}$ (comprising longitude, latitude, and time dimensions), we compute the three-dimensional discrete Fourier transform. We then generate surrogate fields by replacing the original Fourier phases with random variables uniformly distributed over the interval $[0, 2\pi)$, while strictly preserving the original Fourier amplitudes. Applying an inverse 3D Fourier transform yields the surrogate sample $\mathbf{X}_{surr}$. This surrogate sample retains the spatio-temporal power spectrum---and thus the complex spatial-temporal autocorrelation and wave propagation structures---of the original sample $\mathbf{X}$ but is completely devoid of its original physical phase coherence across space and time. 

The identical procedure is applied independently to the second sample $\mathbf{Y}$ to obtain $\mathbf{Y}_{surr}$. By repeatedly calculating our similarity measure for large ensembles of such surrogate pairs ($\mathbf{X}_{surr}$, $\mathbf{Y}_{surr}$), we empirically build the null distribution of $S_d$. The similarity between the actual climate realizations is considered statistically significant if the empirical value of $S_d$ exceeds a chosen percentile (e.g., the 95th percentile) of this null distribution. 

It is worth noting that while the 3D space-time Fourier transform is fully adequate for regional rectangular grids, this procedure can be naturally extended to global climate analyses in future studies by replacing the spatial Fourier components with a spherical harmonics decomposition while retaining the 1D temporal Fourier transform.

\subsection{Modularity function and partitioning}
To identify distinct climates within the multi-model ensemble, we represent the ensemble as a fully connected, undirected graph. Each node corresponds to a single climate realization from any of the evaluated ESMs. The edge weights between any two nodes $i$ and $j$ are initialized using our pairwise similarity measure, $W_{ij} = S_d(i, j)$. 

To partition the graph into communities of realizations---where each community represents a specific dynamical regime or ``climate''---we employ a network community detection approach based on modularity maximization. We utilize Newman's spectral method \cite{Newman2006} for this task, which has demonstrated its efficacy in climate science for identifying weather regimes \cite{Mukhin2022, Mukhin2025}. The modularity function $Q$ quantifies the density of links inside communities compared to the expected density of links between communities in a random graph with the same degree distribution. For a weighted network, it can be explicitly expressed as:
\begin{equation}
Q = \frac{1}{2m} \sum_{i,j} \left( W_{ij} - \frac{k_i k_j}{2m} \right) \delta(c_i, c_j),
\end{equation}
where $W_{ij}$ are the elements of the adjacency (weight) matrix, $k_i = \sum_j W_{ij}$ is the weighted degree (strength) of node $i$, $m = \frac{1}{2} \sum_{i,j} W_{ij}$ is the total edge weight of the network, $c_i$ denotes the community to which node $i$ is assigned, and $\delta(c_i, c_j)$ is the Kronecker delta, which yields 1 if nodes $i$ and $j$ belong to the same community ($c_i = c_j$) and 0 otherwise. By maximizing $Q$, we partition the multi-model ensemble into an optimal set of clusters.

Importantly, the modularity $Q$ depends on the dimension $d$ via the adjacency matrix $W_{ij}$. This dimension, which defines the embedding space of the dominant modes, serves as a free prior parameter of the method. It can either be chosen based on physical considerations---provided we have prior knowledge regarding the actual number of dynamical variables governing the phenomenon (as in the analysis presented below)---or determined empirically by testing various values of $d$ and selecting the one that maximizes the evidence of metastability within the ensemble. If ``multiple climates'' genuinely exist within the ensemble, an optimal range for $d$ is expected to emerge. This is because, as $d$ increases, the $d$-dimensional principal subspaces reconstructed from different samples tend to converge, eventually coinciding completely when $d$ reaches the full state space dimension $D$ (in practice, we can expect this convergence to occur much earlier for ESMs, since all models share fundamentally similar core physical equations).

\subsection{Classifying the reanalysis samples}

The obtained baseline partition allows us to classify the observed historical realizations (reanalyses) without disrupting the established multi-model graph topology. For a given reanalysis sample, we compute its similarity $S_d$ (and the corresponding edge weights) with all existing nodes and sequentially assign it to each previously identified cluster. Instead of re-clustering the entire network, we simply calculate the specific contribution of the reanalysis node to the overall modularity for each assignment, leaving the baseline partition strictly unchanged.

The reanalysis sample can then assigned to the cluster that maximizes this node-specific modularity contribution. This maximum contribution explicitly identifies the ESM-generated climate that best accommodates the real-world dynamics. Furthermore, because this modularity contribution can range from positive values (indicating structural affinity) to strictly negative values (indicating topological incompatibility), the spectrum of these contributions across all clusters provides a robust, quantitative measure of the relative correspondence between the true climate system and the various metastable regimes.

\section{Data and results}
\label{sec:results}

\subsection{Data and preprocessing}
\label{subsec:data}

To demonstrate the proposed methodology, we focus on the El Ni\~no--Southern Oscillation (ENSO) dynamics. We use monthly Sea Surface Temperature (SST) outputs on a $2.5^\circ \times 2.5^\circ$ spatial grid from a set of Earth System Models provided by the second phase of the Multi-Model Large Ensemble Archive (MMLEA2) \cite{MMLEA2}. We specifically opted for MMLEA2 over the standard CMIP archive because MMLEA2 provides truly large ensembles of initial-condition realizations for individual models. This extensive sampling is highly advantageous for extracting robust, statistically significant cluster properties and resolving the internal phase-space structures of the models. 

The analysis is performed over the tropical Pacific region, defined by the coordinates $20^\circ\mathrm{S}$--$20^\circ\mathrm{N}$ and $135^\circ\mathrm{E}$--$80^\circ\mathrm{W}$. Our primary analysis is based on the historical experiments covering the period from 1950 to 2014. To further evaluate how the identified baseline climates project into the future, we also incorporate continuous future realizations from two different emission scenarios (SSP3-7.0 and SSP5-8.5) starting from 2015. 

The preprocessing of the raw SST fields was performed in two steps to isolate the internal climate variability without distorting the underlying phase space geometry. First, to eliminate the dominant seasonal forcing, SST anomalies were calculated by subtracting the mean annual cycle (i.e., the monthly climatology) independently for each individual realization. 

Second, we centered the data by subtracting the grand ensemble mean. Crucially, this mean was calculated across \textit{all} available historical realizations from \textit{all} models combined, rather than computing model-specific ensemble means. This approach strictly adheres to our core hypothesis: if an ESM generates multiple metastable climates, its model-specific ensemble mean is merely a linear mathematical artifact that blends distinct dynamical regimes and does not represent a true physical trajectory. Subtracting the grand ensemble mean effectively removes the shared component of the global warming trend while fully preserving the structural differences (biases) between distinct climate regimes. %

Finally, to map the real-world climate onto the model-generated regimes, we utilized historical observations from three distinct reanalysis datasets: NOAA ERSST v5 \cite{Huang2017_ERSSTv5}, HadISST1 \cite{Rayner2003_HadISST1}, and COBE-SST2 \cite{Hirahara2014_COBESST2}. These observational datasets were processed over the same 1950--2014 historical period, converted to anomalies, and interpolated onto the identical $2.5^\circ \times 2.5^\circ$ model grid to ensure strict geometric consistency with the ESM ensemble. 

The details of the MMLEA2 dataset utilized in this study, including the total number of historical and future scenario realizations per model, are summarized in the first two columns of Table \ref{tab:models}.

\begin{table*}[t]
\caption{Summary of the MMLEA2 Earth System Models used in the analysis. The ``Realizations'' section details the total number of available ensemble members for the historical period (1950--2014) and two continuous future emission scenarios (SSP3-7.0 and SSP5-8.5). The ``Cluster Hist'' section shows the distribution of the historical realizations across the four identified geometric climates (C1--C4). The subsequent ``Cluster SSP3-7.0'' and ``Cluster SSP5-8.5'' sections do not represent a new clustering of future data; rather, they indicate the number of available future trajectories that are direct continuations of the historical realizations assigned to each respective baseline cluster.}
\label{tab:models}
\centering
\scriptsize
\setlength{\tabcolsep}{4.5 pt}
\begin{tabular}{l|rrr|cccc|cccc|cccc}
\toprule
& \multicolumn{3}{c|}{\textbf{Realizations}}
& \multicolumn{4}{c|}{\textbf{Cluster Hist}}
& \multicolumn{4}{c|}{\textbf{Cluster SSP3-7.0}}
& \multicolumn{4}{c}{\textbf{Cluster SSP5-8.5}} \\
\cmidrule(lr){2-4}\cmidrule(lr){5-8}\cmidrule(lr){9-12}\cmidrule(lr){13-16}
\textbf{Model}
& \textbf{Hist}
& \textbf{SSP3-7.0}
& \textbf{SSP5-8.5}
& \textbf{C1}
& \textbf{C2}
& \textbf{C3}
& \textbf{C4}
& \textbf{C1}
& \textbf{C2}
& \textbf{C3}
& \textbf{C4}
& \textbf{C1}
& \textbf{C2}
& \textbf{C3}
& \textbf{C4} \\
\midrule
ACCESS-ESM1-5  & 40  & 40  & 40 & 0  & 0   & 9  & 31 & 0 & 0  & 9   & 31 & 0  & 0  & 9  & 31 \\
CanESM2        & 50  & 0   & 0  & 2  & 0   & 0  & 48 & 0 & 0  & 0   & 0  & 0  & 0  & 0  & 0  \\
CanESM5        & 40  & 25  & 25 & 0  & 0   & 0  & 40 & 0 & 0  & 0   & 25 & 0  & 0  & 0  & 25 \\
CESM1-CAM5     & 39  & 0   & 0  & 0  & 0   & 38 & 1  & 0 & 0  & 0   & 0  & 0  & 0  & 0  & 0  \\
CESM2          & 100 & 100 & 0  & 0  & 0   & 99 & 1  & 0 & 0  & 99  & 1  & 0  & 0  & 0  & 0  \\
CSIRO-Mk3-6-0  & 30  & 0   & 0  & 0  & 19  & 8  & 3  & 0 & 0  & 0   & 0  & 0  & 0  & 0  & 0  \\
E3SM-1-0       & 14  & 14  & 0  & 0  & 0   & 9  & 5  & 0 & 0  & 9   & 5  & 0  & 0  & 0  & 0  \\
EC-Earth3      & 23  & 0   & 3  & 0  & 0   & 23 & 0  & 0 & 0  & 0   & 0  & 0  & 0  & 3  & 0  \\
GFDL-ESM2M     & 30  & 0   & 0  & 1  & 0   & 7  & 22 & 0 & 0  & 0   & 0  & 0  & 0  & 0  & 0  \\
GFDL-SPEAR-MED & 30  & 0   & 30 & 0  & 0   & 13 & 17 & 0 & 0  & 0   & 0  & 0  & 0  & 13 & 17 \\
IPSL-CM6A-LR   & 32  & 11  & 6  & 0  & 0   & 0  & 32 & 0 & 0  & 0   & 11 & 0  & 0  & 0  & 6  \\
MIROC-ES2L     & 30  & 1   & 1  & 30 & 0   & 0  & 0  & 1 & 0  & 0   & 0  & 1  & 0  & 0  & 0  \\
MIROC6         & 50  & 0   & 50 & 50 & 0   & 0  & 0  & 0 & 0  & 0   & 0  & 50 & 0  & 0  & 0  \\
MPI-ESM        & 100 & 0   & 0  & 0  & 100 & 0  & 0  & 0 & 0  & 0   & 0  & 0  & 0  & 0  & 0  \\
MPI-ESM1-2-LR  & 50  & 30  & 30 & 0  & 50  & 0  & 0  & 0 & 30 & 0   & 0  & 0  & 30 & 0  & 0  \\
UKESM1-0-LL    & 17  & 16  & 5  & 0  & 0   & 0  & 17 & 0 & 0  & 0   & 16 & 0  & 0  & 0  & 5  \\
\midrule
\textbf{Total}  & \textbf{675} & \textbf{237} & \textbf{190}
& \textbf{83} & \textbf{169} & \textbf{206} & \textbf{217}
& \textbf{1} & \textbf{30} & \textbf{117} & \textbf{89}
& \textbf{51} & \textbf{30} & \textbf{25} & \textbf{84} \\
\bottomrule
\end{tabular}
\end{table*}

\subsection{Graph optimization and the optimal subspace dimension}
\label{subsec:optimization}

\begin{figure*}[t]
\centering
\includegraphics[width=\textwidth]{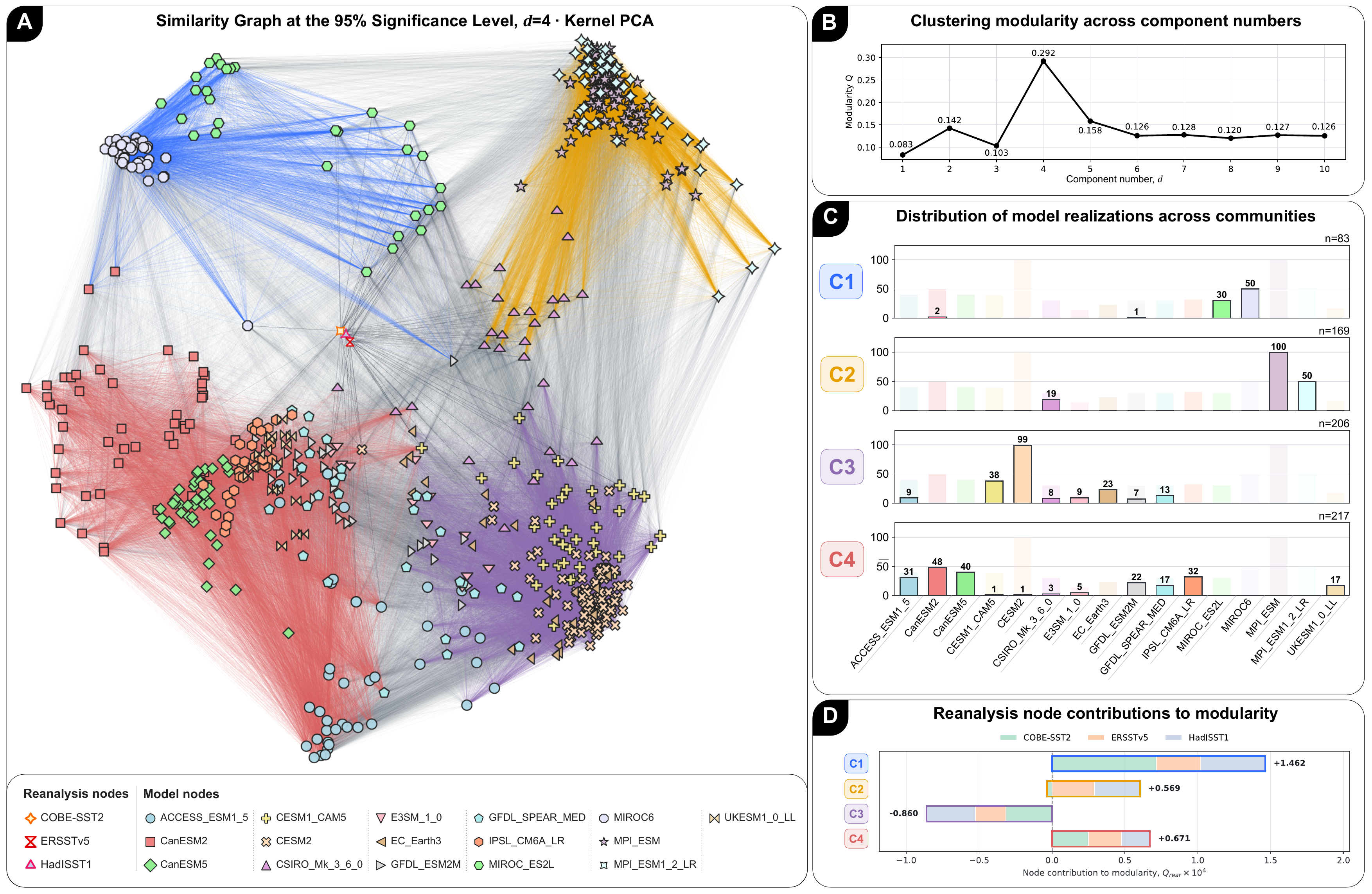} 
\caption{Network graph analysis and clustering of the MMLEA2 historical ensemble. (A) Two-dimensional Kernel PCA projection of the similarity graph constructed in the $d=4$ principal subspace at the $95\%$ significance level. Nodes represent individual model realizations (marker shapes indicate specific ESMs), and colors denote the four identified climate clusters (C1--C4). Edge opacity reflects the pairwise similarity $S_d$. (B) Dependence of the graph modularity $Q$ on the principal subspace dimension $ncomp$ ($d$), exhibiting a distinct global maximum at $d=4$. (C) Distribution of historical realizations from different models across the four clusters, illustrating both multi-model blending within specific climates and intra-model heterogeneity (cf. Table \ref{tab:models}). (D) Reanalysis node contributions to the total graph modularity ($\Delta Q \times 10^4$). All three observational datasets (NOAA ERSST v5, HadISST1, and COBE-SST2) unanimously yield the maximum modularity increment when assigned to cluster C1, indicating that the real-world climate is topologically most compatible with the C1 regime.}
\label{fig:clustering}
\end{figure*}

To construct the network graph and partition the ensemble, the parameter $d$---the dimension of the principal subspaces used in the similarity metric $S_d$---must be defined. Rather than fixing this parameter a priori, we determine it empirically by evaluating the graph modularity $Q$ across a range of subspace dimensions. 
As shown in Fig. \ref{fig:clustering}B, the modularity exhibits a distinct global maximum at $d=4$, which indicates that the dominant tropical Pacific climates are best separated and most robustly defined when considering exactly the four leading modes of variability. Consequently, all subsequent network clustering is performed in this optimal 4-dimensional subspace, which captures the essential physics of the observed processes while maximizing the evidence of metastability within the multi-model ensemble.

\subsection{Network topology of the identified climates}
\label{subsec:climates}

Applying the spectral modularity maximization algorithm to the historical ensemble graph at $d=4$ yields a robust partition into four distinct communities, denoted as clusters C1 to C4. The topological structure of this partitioned graph is visualized in Figure \ref{fig:clustering}A using a Kernel Principal Component Analysis (KPCA) projection.

Notably, the clusters do not strictly map one-to-one with the individual ESMs, as can be seen from Table \ref{tab:models} and Figure \ref{fig:clustering}C. First, different models frequently share the same geometric subspace, forming highly populated, multi-model clusters of realizations. For example, cluster C3 acts as a shared regime for the CESM family (CESM1-CAM5, CESM2) and EC-Earth3, while cluster C4 heavily aggregates realizations from CanESM2/5, IPSL-CM6A-LR, and UKESM1-0-LL. In contrast, cluster C1 consists almost entirely of the MIROC model family, exhibiting the highest model-specificity, while cluster C2 is dominated by the MPI-ESM family. 

Second, several models exhibit pronounced intra-model heterogeneity, populating multiple distinct clusters. For instance, the realizations of CSIRO-Mk3-6-0 are split across three different clusters (19 in C2, 8 in C3, and 3 in C4), and GFDL-ESM2M similarly distributes across C1, C3, and C4. Furthermore, ACCESS-ESM1-5 and GFDL-SPEAR-MED are split between C3 and C4. This broad distribution indicates that a single ESM can generate topologically distinct climates purely depending on initial conditions. 

Crucially, identifying these historical clusters allows us to trace available future projections (SSP3-7.0 and SSP5-8.5 scenarios) back to their specific dynamical roots. The ``Cluster SSP3-7.0'' and ``Cluster SSP5-8.5'' columns in Table \ref{tab:models} do not represent a new clustering of the future data; rather, they indicate the number of available future trajectories that serve as direct continuations of the historical realizations assigned to each respective cluster. If the true climate system can be matched to a specific cluster during the historical period, this mapping immediately isolates a specific subset of future projections to be used for future forecasting, thus discarding the divergent trajectories of the remaining clusters.

When we sequentially assign the three reanalysis samples to the four identified clusters (as outlined in Section \ref{sec:methods}), all three observational datasets unanimously yield the maximum contribution to modularity for cluster C1 (Fig. \ref{fig:clustering}D), alongside positive contributions to clusters C4 and C2. Assigning the observations to cluster C3, in contrast, results in a sharp decrease in modularity, indicating that the real-world climate is topologically incompatible with the C3 regime.

\begin{figure*}[t]
\centering
\includegraphics[width=\textwidth]{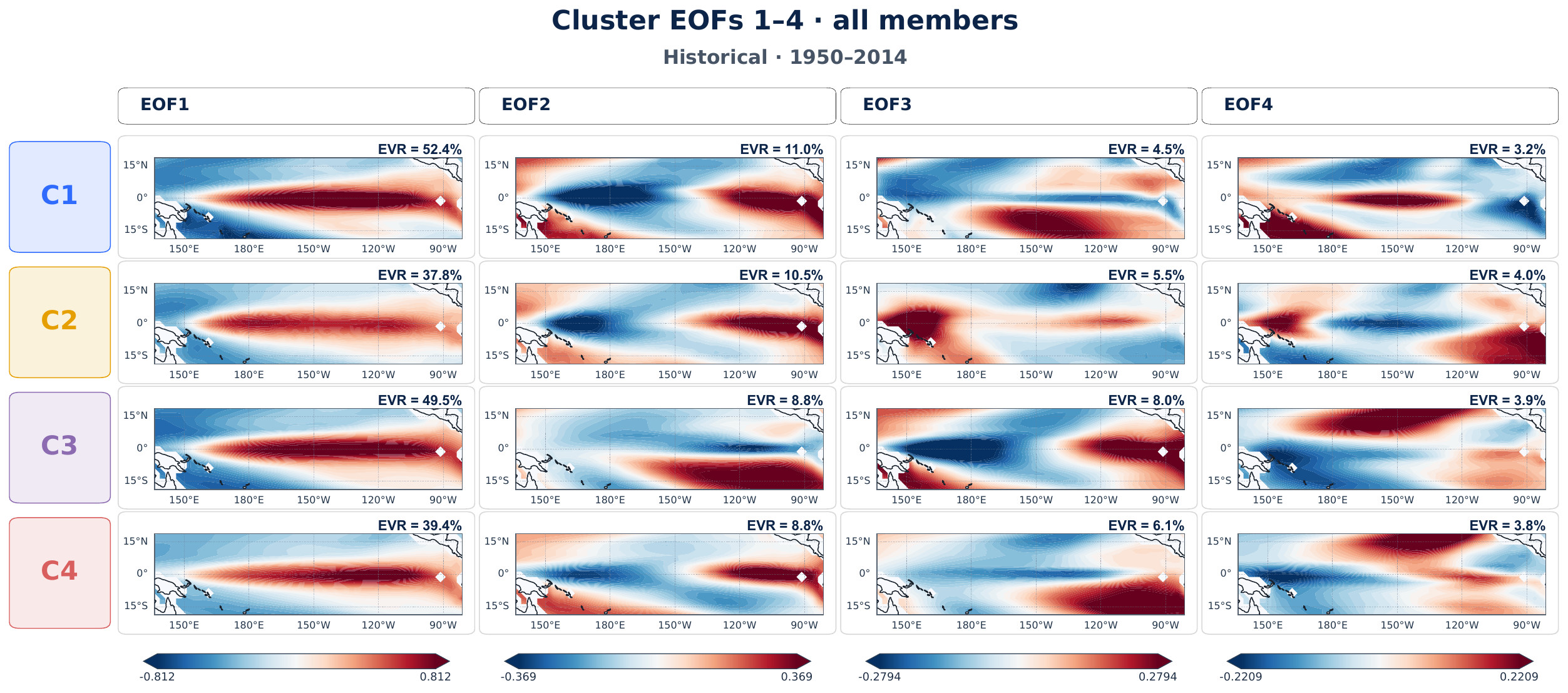}
\caption{Spatial characteristics of the identified climate clusters for the historical period (1950--2014). The figure displays the first four Empirical Orthogonal Functions (EOFs) of the SST anomalies calculated across all realizations within each respective cluster (C1--C4). Although the primary canonical ENSO pattern (EOF1) is universally present, it exhibits noticeable spatial variations across the clusters---such as zonal shifts in the centers of action and variations in local extrema---and its Explained Variance Ratio (EVR) varies significantly, ranging from 37.8\% in C2 to 52.4\% in C1. The higher-order modes (EOF2--4) exhibit unique spatial structures and variance distributions, defining the distinct geometric subspaces that underlie the graph partition.}
\label{fig:eofs}
\end{figure*}

\begin{figure*}[t]
\centering
\includegraphics[width=0.8\textwidth]{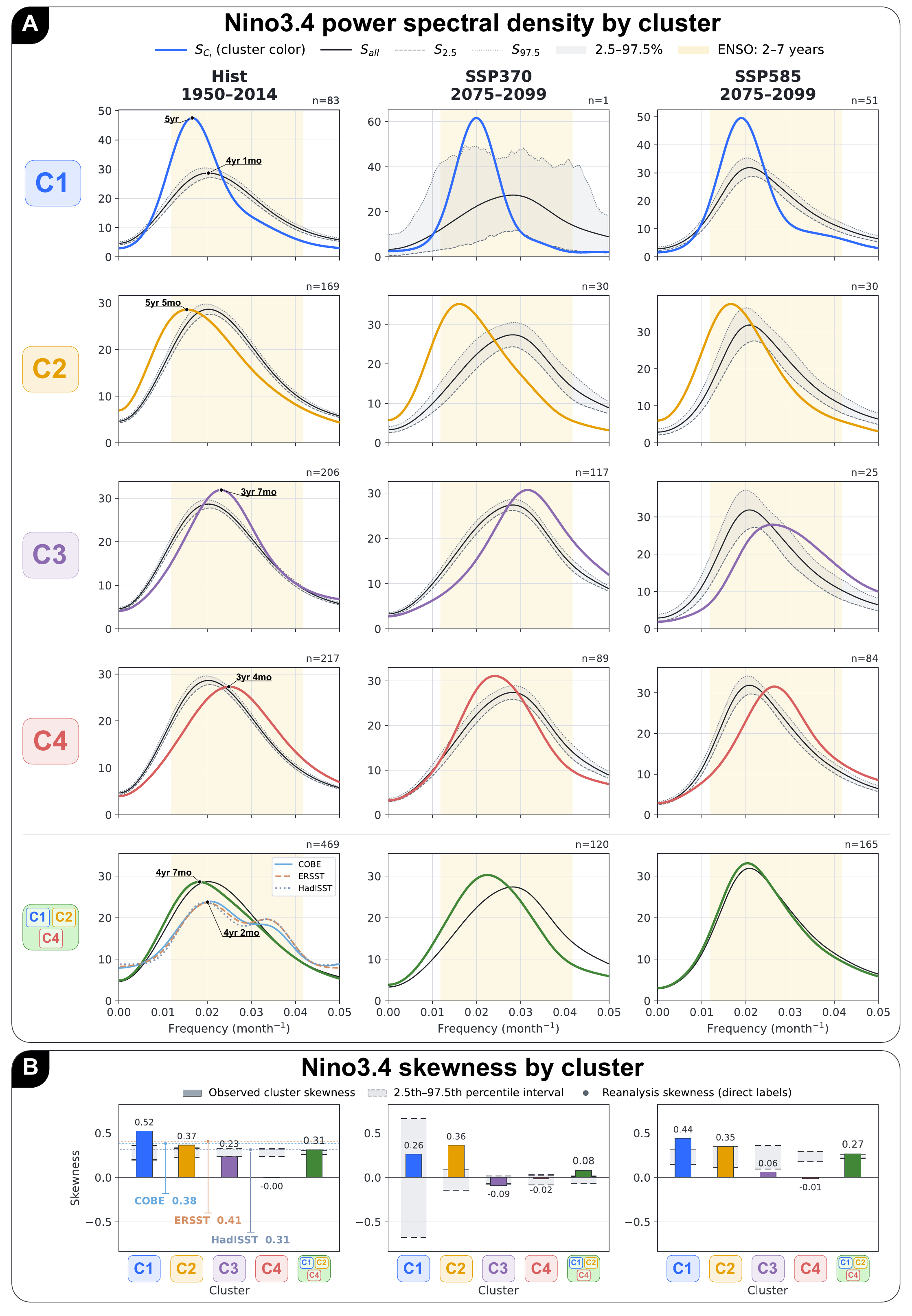}
\caption{Dynamical and statistical properties of the Ni\~no3.4 index by cluster. (A) Spectral power for the historical period (1950--2014) and two late-century future projections (2075--2099) under SSP3-7.0 and SSP5-8.5 scenarios. Colored lines represent the mean spectra of each respective cluster, while the solid black line indicates the grand ensemble mean spectrum. Shaded regions denote the 2.5th--97.5th percentile interval of a surrogate null-distribution, constructed by randomly drawing a matching number of realizations from the entire multi-model ensemble. The fifth row shows the spectra of the combined C1, C2, and C4 community, as well as the reanalysis spectra for the historical period. The spectra are computed using the windowed Blackman--Tukey correlogram \cite{Kay1981} with a Blackman window of size 120 months. (B) Statistical skewness of the Ni\~no3.4 index. The historical positive skewness observed in the reanalysis datasets (ERSST, HadISST, COBE) is indicated by labeled markers and colored dashed lines. Black dashed lines and shaded bars represent the corresponding 2.5th--97.5th percentile spread of the surrogate ensemble.}
\label{fig:spectra_skewness}
\end{figure*}

\subsection{Physical properties and validation of the identified climates}
\label{subsec:physics}

To understand the physical characteristics of the network communities, we considered the spatial patterns, spectral characteristics, and statistical moments of the identified clusters. Figure \ref{fig:eofs} displays the first four Empirical Orthogonal Functions (EOFs) for each historical climate cluster. While all clusters reproduce the canonical equatorial warming in their primary mode (EOF1), its longitudinal distribution as well as the fraction of the total variance captured by this mode differ substantially, peaking at 52.4\% in C1 and dropping to 37.8\% in C2. For example, cluster C2 exhibits a westward shift of SST anomalies, while the pattern in C4 is more localized in the eastern part of the basin. The higher-order modes (particularly EOF2 and EOF3) are known to reflect ocean heat content accumulation, which acts as a fundamental precursor and predictor of ENSO transitions \cite{Seleznev2022}. The distinct spatial orientations of these modes across the clusters signify possible differences in the underlying physical mechanisms driving the phenomenon in each regime.

Beyond spatial geometry, the clusters represent different dynamical regimes. As shown in Figure \ref{fig:spectra_skewness}A, the power spectra of the Ni\~no3.4 index (normalized to unit variance) reveal distinct dominant periodicities. While the grand ensemble mean exhibits a broad spectrum, the individual clusters isolate more specific, narrow-band oscillatory behaviors. Cluster C3, for instance, exhibits a pronounced high-frequency cycle with a peak at approximately 3.4 years. In contrast, cluster C1 is characterized by a lower-frequency peak at 5 years, while C2 is heavily influenced by decadal variability (peaking beyond 7 years). Notably, when tracing these historical clusters into the late-21st-century projections (SSP3-7.0 and SSP5-8.5), these unique spectral ``fingerprints'' remain remarkably stable. This temporal persistence indicates that in the majority of the experiments, ENSO internal dynamics are resilient to external forcing, although specific characteristics depend on the model and initial conditions. 

Based on the assignment of reanalyses to clusters shown in Fig.~\ref{fig:clustering}D, we can filter out a large portion of the SSP3-7.0 projections belonging to C3, which otherwise introduce a strong shift of the ensemble spectral peak toward higher frequencies (Fig.~\ref{fig:spectra_skewness}A). This grand ensemble shift occurs partly due to the near absence of C1 realizations in the SSP3-7.0 ensemble. However, our analysis mitigates this statistical artifact: by isolating the dynamically relevant clusters, we find that ENSO variability will likely remain within its historical frequency band under both future scenarios, dominated by the C1-like spectral peak at approximately 5 years. It is also worth noting that the spectra calculated for the real climate contain a secondary high-frequency peak, which is not present at all in the ESMs' Ni\~no3.4 data.   

Besides periodicity, another important dynamical feature of ENSO is the asymmetry in duration and amplitude between the warm (El Ni\~no) and cold (La Ni\~na) phases, which can be represented by the skewness of the Ni\~no3.4 index distribution \cite{Burgers1999}. As shown in Figure \ref{fig:spectra_skewness}B, the historical C1 cluster is characterized by a strong positive skewness (0.52), indicating stronger nonlinearity \cite{An2004} compared to cluster C3, which exhibits a negative skewness (-0.25), and the near-symmetric cluster C4 (zero skewness). By discarding the non-physical negative and near-zero skewness projections of cluster C3 in the SSP3-7.0 and SSP5-8.5 scenarios, we conclude that the Ni\~no3.4 index will likely preserve its positive skewness through the end of the 21st century. However, the influence of cluster C4, which also yields a positive modularity contribution for reanalyses, may slightly dampen the projected ensemble skewness toward zero.

\section{Discussion and conclusion}

The proposed method for clustering Earth System Model (ESM) ensembles, applied to tropical Pacific SST variability, reveals significant heterogeneity in ENSO dynamics. This heterogeneity can be interpreted as the existence of ``multiple climates'' within the multi-model phase space, thereby confirming the nonlinear hypothesis stated in the Introduction. It is worth noting that the similarity measure $S_d$ used for the network clustering is purely geometrical; it accounts only for the mutual orientation of the dominant principal subspaces and does not explicitly incorporate dynamical or spectral constraints. However, because all ESMs share foundational dynamical cores derived from the same physical principles (e.g., ocean-atmosphere hydrodynamics, mass and energy balances), these geometric separations naturally translate into distinct dynamical footprints. As demonstrated, each geometric cluster exhibits its unique physical properties, including distinct Fourier spectra and statistical skewness.

As observed, some clusters (e.g., C1 and C2) are almost entirely populated by specific model families. Setting aside the context of structural biases between the models---and operating under the assumption that a structurally distinct model might capture true climate properties missed by the broader ensemble---it is practically expedient to treat these highly model-specific clusters as distinct metastable regimes of the climate system. Conversely, clusters C3 and C4 transcend individual model boundaries, forming at the intersection of various ESMs. This multi-model blending highlights the potential complementarity of different models when analyzing shared climate regimes. 

A primary limitation of the presented approach is the highly disparate number of realizations available across different models, particularly regarding their future projections. For example, cluster C1 contains only a single realization under the SSP3-7.0 scenario, rendering prognostic assessments for this specific pathway statistically insignificant (see Fig.~\ref{fig:spectra_skewness}A). If a future large ensemble archive were to provide a more comprehensive and balanced matrix of continuous historical-to-future realizations across all ESMs, it would significantly enhance the interpretability and predictive robustness of this topological method. Therefore, the continued expansion of large ensemble initiatives, such as the MMLEA, remains critical for advancing nonlinear climate forecasting.

The ENSO analysis presented in this study serves primarily as a proof-of-concept illustrating the method's capabilities. We consider the problem of optimal dynamic variable selection to be beyond the scope of this initial work, although it comes to the forefront in more complex applications, such as global climate analysis aimed at refining Earth's mean temperature projections. Standard EOF decomposition will likely be inefficient for such global-scale applications due to the heavy-tailed nature of the variance spectra (see, e.g., \cite{Mukhin2015}). Adapting this graph-theoretic, subspace-based classification framework to address these broader global climate challenges is the focus of our ongoing future research.

\begin{acknowledgments}
The work is supported by the Russian Science Foundation (grant \#22-12-00388-$\Pi$). Data collection and preprocessing were supproted by the project \#075-02-2026-736 of the Program for the
Development of the Regional Scientific and Educational Mathematical Center ``Mathematics of
Future Technologies''.
\end{acknowledgments}

\section*{Author Declaration}
\subsection*{Conflict of Interest}
The authors have no conflicts to disclose.
\subsection*{Author Contributions}
D.M. contributed to the conceptualization, method development, and writing of the manuscript. S.S. performed the numerical calculations and created the figures. All authors analyzed the results and edited the manuscript.

\section*{Data Availability Statement}
The data that support the findings of this study are openly available in MMLEA2 \cite{MMLEA2} archive at \url{https://www.cesm.ucar.edu/community-projects/mmlea/v2}.

\end{document}